\documentclass[amsfonts,amsmath,prd,preprint,nofootinbib,superscriptaddress]{revtex4}
\usepackage{amsfonts}
\usepackage{graphicx}
\usepackage[breaklinks=true]{hyperref}
\usepackage{color}
\newcommand{\beq}{\begin{equation}}
\newcommand{\eeq}{\end{equation}}

\begin{document}

\title{Convexity and the energy bound of BPS strings in exponential electrodynamics}

\author{H.~S.~Ramadhan}
\email{hramad@sci.ui.ac.id}
\thanks{{\bf Corresponding author.}}
\thanks{ORCID: \href{https://orcid.org/0000-0003-0727-738X}
{0000-0003-0727-738X}}
\affiliation{Departemen Fisika, FMIPA, Universitas Indonesia, Depok 16424, Indonesia}

\author{I.~Prasetyo}
\email{ilham.prasetyo@sampoernauniversity.ac.id}
\thanks{ORCID: \href{https://orcid.org/0000-0002-0879-7777}
{0000-0002-0879-7777}}
\affiliation{Department of Mechanical Engineering, FET, Sampoerna University, Jakarta 12780, Indonesia}
\affiliation{General Education Unit, FASE, Sampoerna University, Jakarta 12780, Indonesia}


\begin{abstract}
  We study Bogomol'nyi--Prasad--Sommerfield (BPS) strings in the Abelian Higgs model with exponential electrodynamics and show that the convexity of the magnetic energy density $g(B)$ controls their existence, their energy bound and the propagation of the extraordinary mode. The stressless conditions reduce the gauge sector to the algebraic relation $Xe^{-bX}=\Sigma(f)$, solved in closed form by the Lambert-$W$ function. The constitutive map has a maximum, so the BPS branch exists if and only if $bq^2\le1/e$, and the core field is bounded by $\sqrt e\,q$. Since $v_\perp^2=Bg''/g'$, this bound coincides with the loss of hyperbolicity at the core, a consequence of the maximum of $g'(B)$. Because $g<1/b$ saturates, the bound $E\ge2\pi n$ holds only for $bB^2\le1$, and the BPS string, with tension $2\pi n$ independent of $b$, is a local minimum for $bq^2<1/e$ but not a global one. The sign of the exponent for which the extraordinary mode is subluminal therefore carries a price: the energy bound is no longer global and the coupling is restricted. For the opposite sign, $g$ is convex for all $B$ and the bound is global, but the extraordinary mode is superluminal. 
\end{abstract}

\maketitle

\section{Introduction}
\label{sec:intro}

Nonlinear electrodynamics (NLED) extends Maxwell theory to the strong-field regime. Its history dates back to the Born--Infeld theory~\cite{Born:1934gh}, introduced to regularize the divergent self-energy of a point charge, and to the Euler--Heisenberg effective Lagrangian~\cite{Heisenberg:1936nmg}, which describes nonlinear electromagnetic interactions induced by quantum corrections. A central issue is the causal propagation of electromagnetic disturbances. In Maxwell theory, small perturbations propagate on the light cone, independently of the field strength. In NLED, by contrast, the characteristic surfaces depend on the background field and on the first and second derivatives of the Lagrangian with respect to the field invariants, so that a generic model is birefringent, the Born--Infeld theory being singled out by the absence of both birefringence and shock waves. Necessary and sufficient conditions for causal propagation in the Plebia\'nski class were derived in Ref.~\cite{Schellstede:2016zue}, and causality together with unitarity implies convexity of the effective Lagrangian~\cite{Shabad:2011hf}. Well-behaved weak-field dynamics does not guarantee hyperbolic propagation in strong backgrounds: many models that are causal for weak fields develop superluminal characteristics, or lose hyperbolicity altogether, beyond a model-dependent field scale~\cite{Russo:2024kto,Russo:2024xnh,Russo:2024llm}.

Topological strings provide a natural setting in which the consequences of
nonlinear gauge dynamics can be explored. The Abelian--Higgs model supports relativistic vortex (or string) solutions~\cite{Nielsen:1973cs} which carry a quantized magnetic flux, and may arise from symmetry-breaking phase transitions in the early universe~\cite{Kibble:1976sj,Vilenkin:2000jqa}. When the scalar self-coupling is tuned to the gauge coupling, the second-order Euler--Lagrange equations reduce to first-order Bogomol'nyi--Prasad--Sommerfield (BPS) equations~\cite{Bogomolny:1975de,Prasad:1975kr}, and the energy per unit length saturates a topological lower bound. The first-order equations are much easier to solve than the full system, and in the canonical Maxwell--Higgs theory the bound guarantees that the solution minimizes the energy in its topological sector. For a nonlinear gauge sector the situation is different: the magnetic field becomes the solution of an implicit constitutive relation, the Bogomol'nyi completion of squares no longer yields explicit first-order equations, and a BPS structure exists in general only under conditions on the model. Several procedures have therefore been developed to construct BPS equations beyond the canonical theory. These include the strong necessary condition~\cite{Sokalski:2001wk}, the first-order formalism~\cite{Bazeia:2005tj,Bazeia:2017nas}, the on-shell method~\cite{Atmaja:2014fha}, the completion of squares with an auxiliary function (for $k$-generalized gauge dynamics)~\cite{Casana:2015cla}, the first-order Euler--Lagrange (FOEL) formalism~\cite{Adam:2016ipc}, and the BPS Lagrangian method~\cite{Atmaja:2015umo}.

Among these procedures, the stressless condition has a simple physical interpretation: it imposes, locally, the stationarity of the energy under rescalings of the transverse plane, by requiring $T^r{}_r=T^\theta{}_\theta=0$. The idea goes back to the analysis of Abelian--Higgs vortices by de Vega and
Schaposnik~\cite{deVega:1976xbp}, and it has been developed for generalized vortex models~\cite{Bazeia:2017nas}, non-Abelian Alice
strings~\cite{Acalapati:2023rxf}, and Dirac--Born--Infeld cosmic
strings~\cite{Ramadhan:2025rxj}. Its relevance for nonlinear electrodynamics is that the first-order equations follow directly from the stress conditions, even
when the constitutive relation is implicit and the Bogomol'nyi decomposition is not available at the outset. 

Recently we employed the stressless method in Abelian NLED--Higgs strings~\cite{Prasetyo:2026grq} whose gauge sector is Kruglov electrodynamics~\cite{Kruglov:2016uzf}: a family of nonlinear electrodynamics labeled by a parameter $\sigma$, which
contains Maxwell and Born--Infeld as special cases. The scalar equation retains its Maxwell--Higgs form, while the gauge equation involves the magnetic field through an implicit algebraic constitutive relation, and the potential is then determined by the model. The existence of the BPS branch is governed
by the range of the constitutive map: for $\sigma>1/2$ the map is monotonic and
unbounded, so a BPS branch exists for any positive coupling, whereas for
$0<\sigma\le1/2$, which includes the Born--Infeld case, the map has a finite
maximum and the nonlinear coupling is bounded. 

Exponential electrodynamics is the endpoint of this family: for
$\sigma\to\infty$ the Lagrangian approaches an exponential function
of the field invariant, with the sign of the exponent set by the
sign of the nonlinear parameter. Exponential electrodynamics is
of interest in its own right. At weak fields, it reduces to Maxwell theory with a leading
nonlinear correction of the same form as the quadratic term in the
Euler--Heisenberg effective Lagrangian~\cite{Heisenberg:1936nmg}.
Coupled to general relativity, exponential-type models give rise to
charged BTZ black holes~\cite{Hendi:2012zz}, to asymptotically
Reissner--Nordstr\"om black holes~\cite{Hendi:2013dwa}, or to corrections
of the Reissner--Nordstr\"om solution~\cite{Kruglov:2017xmb}, whose orbits have been studied~\cite{Habibina:2021iuq}.
In cosmology, an exponential model has been shown to drive
accelerated expansion by electromagnetic fields~\cite{Kruglov:2016lqd}.
Beyond gravitational physics, exponential electrodynamics has also
been employed in the context of gauge/gravity duality to investigate
holographic conductivity~\cite{Zangeneh:2016cbv} and the properties of
holographic superconductors, including their critical temperature
and condensation behavior~\cite{Sheykhi:2016meb,Ghotbabadi:2018ahu,Nam:2019sjv}.

The two signs of the exponent are not equivalent. For one sign the extraordinary mode in a magnetic background is superluminal; for the other it is subluminal, but hyperbolicity is lost above a field strength. Both properties are controlled by the convexity of the magnetic energy density, which is also the property on which the energy bound of a BPS construction rests. This suggests asking how the choice of the sign affects BPS strings: whether the BPS branch exists, whether the BPS energy bound holds, and how this is related to propagation in the string core. We note that within the Kruglov family itself, the range $1/2\le\sigma<1$ is already causal in the magnetic sector~\cite{Prasetyo:2026grq,Russo:2024kto,Russo:2024xnh}, so the interest of the exponential endpoint lies in its closed-form structure and in its use in the literature, rather than in a causal advantage.

In this
paper we construct and study BPS strings in exponential electrodynamics, paying
particular attention to the role played by the sign of the exponent. The paper is organized as follows. Section~\ref{sec:model}
introduces the ENEF--Higgs model and the cylindrically
symmetric ansatz, and relates the convexity of the magnetic energy density to the propagation speed. In Sec.~\ref{sec:bps}, we derive the
Bogomol'nyi equations, analyze the admissible constitutive
branch, and establish the energy bound and its domain of validity.
Section~\ref{sec:core} examines the analytical structure
of the vortex core, including the weakly nonlinear and
near-critical regimes. The numerical profiles are presented
in Sec.~\ref{sec:numerics}. Section~\ref{sec:positive} compares the two signs of the exponent, and the conclusions are given in Sec.~\ref{sec:conclusions}. Appendix~\ref{app:collapse} presents a configuration with energy below the BPS tension.

\section{Model and Ansatz}
\label{sec:model}

\subsection{Exponential electrodynamics}

Consider the Kruglov electrodynamics Lagrangian~\cite{Kruglov:2016uzf} with vanishing dual field tensor, $\gamma \mathcal{G}=0$,
\begin{equation}
    \mathcal{L}_{\text{Kruglov}}={1\over b}\left[1-\left(1+{b\mathcal{F}\over\sigma}\right)^\sigma\right],
\end{equation}
where $\mathcal{F}\equiv\frac14F_{\mu\nu}F^{\mu\nu}$, $b$ is the nonlinear parameter and $\sigma$ is the exponent that labels the member of the family. We adopt the metric signature $(+,-,-,-)$. The Lagrangian reduces to Maxwell for $\sigma=1$, while at $\sigma=1/2$ it becomes Born--Infeld. In the limit of $\sigma\to\infty$, the Lagrangian describes the exponential NLED,
\begin{equation}
\label{expkruglov}
    \mathcal{L}_{\text{exp}}={1\over b}\left(1-e^{b\mathcal{F}}\right).
\end{equation}
Kruglov NLED thus interpolates smoothly from Maxwell ($\sigma=1$) to exponential electrodynamics ($\sigma\to\infty$).

Despite this appealing feature, the (pure) exponential model with a positive exponent exhibits an undesirable property concerning the propagation of electromagnetic disturbances. To see this, consider small electromagnetic perturbations $F_{\mu\nu}=\bar{F}_{\mu\nu}+f_{\mu\nu}$ around a constant magnetic background $\mathbf{\bar{B}}$~\cite{Schellstede:2016zue,Russo:2024xnh,Boillat:1970gw}. The field equation, $\partial_\mu\left(\mathcal{L}_{\mathcal{F}}F^{\mu\nu}
    \right)=0$, yields
\begin{equation}
    \partial_\mu\left[
\mathcal{L}_{\mathcal{F}}f^{\mu\nu}
+\mathcal{L}_{\mathcal{F}\mathcal{F}}\delta\mathcal{F}\,\bar{F}^{\mu\nu}
    \right]=0, \qquad \delta\mathcal{F}
    =\frac{1}{2}\bar{F}^{\alpha\beta}f_{\alpha\beta},
\end{equation}
where $\mathcal{L}_{\mathcal{F}}\equiv\partial\mathcal{L}/\partial\mathcal{F}$ and $\mathcal{L}_{\mathcal{F}\mathcal{F}}\equiv\partial^2\mathcal{L}/\partial\mathcal{F}^2$.

Expanding the perturbed Lagrangian to quadratic order, $\mathcal{L}\approx\mathcal{L}^{(0)}+\mathcal{L}^{(1)}+\mathcal{L}^{(2)}+\cdots$, gives
\begin{equation}
    \mathcal{L}^{(2)}
=\frac{\mathcal{L}_{\mathcal{F}}}{2}
    \left(\boldsymbol{\beta}^2-\boldsymbol{\epsilon}^2\right)
    +\frac{\mathcal{L}_{\mathcal{F}\mathcal{F}}}{2}
    \left(\mathbf{\bar{B}}\cdot\boldsymbol{\beta}\right)^2,
\end{equation}
where $\boldsymbol{\epsilon}$ and $\boldsymbol{\beta}$ are the perturbed
electric and magnetic fields, respectively. A plane wave propagating perpendicular to the background magnetic field, $\mathbf{k}=k\hat{\mathbf{x}}$, with
extraordinary polarization
$\boldsymbol{\epsilon}=\epsilon_y\hat{\mathbf{y}}$ and
$\boldsymbol{\beta}=\beta_z\hat{\mathbf{z}}$, yields the squared phase velocity
\begin{equation}
\label{vphase}
    v_\perp^2=1+\bar{B}^2
\frac{\mathcal{L}_{\mathcal{F}\mathcal{F}}}
    {\mathcal{L}_{\mathcal{F}}}=1+b\,\bar{B}^2 > 1 \qquad\forall\, b>0,\quad \bar{B}\neq0.
\end{equation}
The extraordinary electromagnetic mode is superluminal in the Minkowski background, in contrast with the ordinary mode, which propagates at the speed of light. The model is therefore birefringent, as is generic for exponential electrodynamics~\cite{Gaete:2014nda,Kruglov:2016uzf}, and it violates the causality criteria~\cite{Shabad:2011hf,Russo:2024xnh}.

We therefore adopt the {\it exponential nonlinear electromagnetic field} (ENEF) model introduced by Hendi~\cite{Hendi:2012zz,Hendi:2013dwa}, with the Lagrangian
\begin{equation}
    \mathcal{L}_{\text{ENEF}}
    ={1\over b}\left(e^{-b\mathcal{F}}-1\right).
\end{equation}
Note that $\mathcal{L}_{\text{ENEF}}$ is Eq.~\eqref{expkruglov} with $b\to-b$. In contrast to the previous model, the corresponding extraordinary-mode propagation speed becomes
\begin{equation}
    v_\perp^2=1-b\,\bar{B}^2.
\end{equation}
It is subluminal for $0<b\,\bar{B}^2<1$, while hyperbolicity requires $b\bar{B}^2<1$. The ENEF model therefore avoids the superluminal propagation encountered in the positive-exponent Kruglov limit, at least within this magnetic-background regime. We shall employ this model in the subsequent construction of BPS vortex solutions.

\subsection{Abelian ENEF--Higgs theory}

The Abelian ENEF--Higgs action is
\begin{align}
S&=\int d^4x\sqrt{-g}\left(|D_\mu\phi|^2-V(|\phi|)+\mathcal{L}_{\text{ENEF}}\right),\label{eq:Lexp}
\end{align}
with $D_\mu\phi=\partial_\mu\phi-iqA_\mu\phi$. We employ the standard static, cylindrically symmetric Nielsen--Olesen ansatz,
\begin{equation}
A_t=A_r=0,\quad A_\theta=\frac{n-a(r)}{q},\quad \phi=f(r)e^{in\theta},
\end{equation}
with boundary conditions:
\begin{align}
f(0)&=0,\quad f(\infty)=1,\nonumber\\
    a(0)&=n, \quad a(\infty)=0.\label{boundary}
\end{align}

Throughout we work in units in which the Higgs vacuum expectation value is $v=1$, so that $f\to1$ at infinity; restoring $v$, the nonlinear parameter enters only through the dimensionless combination $bq^2v^4$.

The only nonvanishing field-strength component is
$F_{r\theta}=-a'(r)/q$, giving a purely magnetic configuration with
\begin{equation}
\mathcal{F}=\frac12\left(\frac{a'}{qr}\right)^2.
\end{equation}
Accordingly, the radial magnetic field is
\begin{equation}
\label{Bar}
B(r)\equiv-\sqrt{2\mathcal{F}}
=-\frac{a'(r)}{qr}. 
\end{equation}
The effective Lagrangian becomes
\begin{equation}
\mathcal{L}=-f'^2-{a^2f^2\over r^2}-V(f)+{1\over b}\left(e^{-b X/2}-1\right),
\end{equation}
with
\begin{equation}
X\equiv2\mathcal{F}=\left({a'\over qr}\right)^2.
\end{equation}

\subsection{Magnetic energy density and convexity}
\label{subsec:convexity}

Consider a general Lagrangian $\mathcal L(\mathcal F)$ with $\mathcal L_{\mathcal F}<0$, so that the weak-field limit has positive energy, and a static purely magnetic field, for which $\mathcal F=B^2/2$. The energy density of the gauge sector is $g(B)=-\mathcal L(B^2/2)$, and
\begin{equation}
  g'(B)=-\mathcal L_{\mathcal F}\,B,\qquad
  g''(B)=-\mathcal L_{\mathcal F}-B^2\mathcal L_{\mathcal F\mathcal F}
  =-\mathcal L_{\mathcal F}\,v_\perp^2(B),
  \label{eq:identity}
\end{equation}
where $v_\perp^2=1+B^2\mathcal L_{\mathcal F\mathcal F}/\mathcal L_{\mathcal F}$ is the squared speed of the extraordinary mode in a constant magnetic background of strength $B$, Eq.~\eqref{vphase}. Eliminating $\mathcal L_{\mathcal F}$ gives $v_\perp^2=Bg''/g'$. Hence $g$ is convex precisely where the background is hyperbolic, $v_\perp^2>0$, and the mode is subluminal where $g'/B$ decreases with $B$. This identity is used throughout: the convexity of $g$ will control the existence of the BPS branch (Sec.~\ref{sec:core}), the domain of validity of the energy bound (Sec.~\ref{subsec:bound}), and the comparison between the two signs of the exponent (Sec.~\ref{sec:positive}).

\section{Bogomol'nyi equations}
\label{sec:bps}

\subsection{Stressless method}

We construct the Bogomol'nyi equations from the energy--momentum tensor,
following the strategy of our earlier study of Kruglov
strings~\cite{Prasetyo:2026grq} and adapting it to the exponential gauge sector.
The idea goes back to de Vega and Schaposnik, who used it for Abelian--Higgs
vortices~\cite{deVega:1976xbp}, and it has since been extended to a variety of
generalized vortex models~\cite{Bazeia:2017nas}.

For static fields with cylindrical symmetry, the only nontrivial component of
$\nabla_\mu T^\mu{}_\nu=0$ is the radial one,
\begin{equation}
\frac{d}{dr}\left(rT^r{}_r\right)=T^\theta{}_\theta,
\end{equation}
and it is satisfied by any solution of the field equations. Integrating it
across the transverse plane, and using the boundary conditions~\eqref{boundary}
together with the finiteness of the energy, which forces the stresses to fall
off faster than $1/r^2$, gives
\begin{equation}
\int_0^\infty r\left(T^r{}_r+T^\theta{}_\theta\right)dr
=\Big[r^2\,T^r{}_r\Big]_0^\infty=0.
\end{equation}
This is Derrick's virial identity~\cite{Derrick:1964ww}; the energy is
stationary under a rescaling of the transverse coordinates. A pointwise
requirement, namely that the radial stress vanish everywhere, is much
stronger. On shell, the conservation law then forces $T^\theta{}_\theta$ to
vanish as well, so that
\begin{equation}
T^r{}_r=T^\theta{}_\theta=0.
\label{eq:stressless}
\end{equation}
Configurations obeying this condition form the stressless, or self-dual,
sector. No transverse force acts to dilate or squeeze such a vortex, exactly as
for the critically coupled Abelian--Higgs model~\cite{deVega:1976xbp}, and
they can be found without ever writing the energy as a sum of squares.

The energy--momentum tensor of our model is~\cite{Ramadhan:2025rxj,Prasetyo:2026grq}
\begin{equation}
T_{\mu\nu}=-g_{\mu\nu}\mathcal{L}+\mathcal{L}_{\mathcal{F}}F_{\mu\lambda}F_{\nu}^{\lambda}+\left(D_{\mu}\phi\right)^*D_{\nu}\phi+\left(D_{\nu}\phi\right)^*D_{\mu}\phi,
\end{equation}
and on the ansatz its nonvanishing diagonal components are
\begin{subequations}
\begin{align}
T^t{}_t&=T^z{}_z=-\mathcal{L},\\
T^r{}_r&=-\mathcal{L}-2f'^2-X\, e^{-b X/2},\\
T^\theta{}_\theta&=-\mathcal{L}-{2a^2f^2\over r^2}-X\,e^{-b X/2},
\end{align}
\end{subequations}
where $T^t{}_t=T^z{}_z$ expresses the boost invariance of the string along its
axis. It is convenient to replace the two conditions in
Eq.~\eqref{eq:stressless} by their difference and sum,
\begin{equation}
T^r{}_r-T^\theta{}_\theta=0,\qquad T^r{}_r+T^\theta{}_\theta=0 .
\end{equation}
The difference contains neither the potential nor the gauge sector, and
directly gives
\beq
f'=\pm\frac{af}{r},
\label{eq:higgs-string}
\eeq
the first of the Bogomol'nyi equations. The sum is self-dual constraint for $k$-generalized gauge
dynamics~\cite{Casana:2015cla}. Combined with Eq.~\eqref{eq:higgs-string}, it
fixes the potential,
\begin{equation}
V(f)=\frac1b\left(e^{-b X/2}-1+b X\,e^{-b X/2}\right).
\label{eq:Vf-string}
\end{equation}
Hence, $V(f)$ is determined by $b$ through $X$, and it
tends to the Maxwell--Higgs potential $q^2(1-f^2)^2/2$ as $b\to0$.

The second Bogomol'nyi equation follows from demanding that these first-order
relations be compatible with the Euler--Lagrange equations. The equation for
$f$ is
\begin{equation}
\left(2rf'\right)'-\frac{2a^2f}{r}-rV_f=0,
\end{equation}
and inserting Eq.~\eqref{eq:higgs-string} reduces it to
\begin{equation}
V_f=\frac{2fa'}{r}.
\end{equation}
Because $V$ depends on $f$ alone, so must $a'/r$. For the gauge profile the
Euler--Lagrange equation reads
\begin{equation}
 \left({a'\over q^2r}e^{-b X/2}\right)'={2af^2\over r},
\end{equation}
and with the help of Eq.~\eqref{eq:higgs-string} it can be integrated once,
\begin{equation}
{a'\over q^2r}\,e^{-b X/2}-f^2=C_a .
\end{equation}
At spatial infinity $X\to0$ and $f\to1$ by Eq.~\eqref{boundary}, so
$C_a=-1$ and
\beq
\label{eq:constitutive-string}
\frac{a'}{q^2r}e^{-b X/2}=\left(f^2-1\right).
\eeq
Eliminating $a'$ through the definition of $X$ then leaves the algebraic relation
\begin{equation}
 \label{eq:gauge-string}
 X\,e^{-b X}=q^2\left(f^2-1\right)^2\equiv \Sigma(f),
\end{equation}
whose admissible solution is analyzed in the next subsection.  

The last steps do not depend on the form of the gauge Lagrangian. For a general $\mathcal L(\mathcal F)$ the difference condition still gives Eq.~\eqref{eq:higgs-string}, and the gauge equation becomes a total derivative, $\left(\mathcal L_{\mathcal F}\,a'/(q^2r)\right)'=-\left(f^2\right)'$. Integrating with the boundary conditions of Eq.~\eqref{boundary} and using Eq.~\eqref{Bar} gives \begin{equation}   g'(B)=q\,(1-f^2),   \label{eq:gprime-general} \end{equation} which for ENEF is Eq.~\eqref{eq:constitutive-string}.

\subsection{Constitutive map, admissible branch, and the closed-form first-order equations}

Eq.~\eqref{eq:gauge-string} is a transcendental algebraic equation in $X$. It admits an exact root in terms of {\it the Lambert-$W$ function}~\cite{Corless:1996zz}
\begin{equation}
X(f)=-\frac{1}{b}W(-u), 
\label{eq:LambertW-string}
\end{equation}
with $u\equiv b\, \Sigma(f)$. In general there are two real branches of the $W(z)$ function, $W_0(z)$ and $W_{-1}(z)$, which meet at the branch point $z=-1/e$~\cite{Corless:1996zz}. To determine which branch is appropriate, define $\Phi(X)\equiv Xe^{-b X}$ so that Eq.~\eqref{eq:gauge-string} can be written as a constitutive map, in the same spirit as for BPS Kruglov strings~\cite{Prasetyo:2026grq}, as follows:
\begin{equation}
\label{PhiG}
   \Phi(X)=\Sigma(f).
\end{equation}

\begin{figure}[h]
    \centering
    \includegraphics[width=0.6\linewidth]{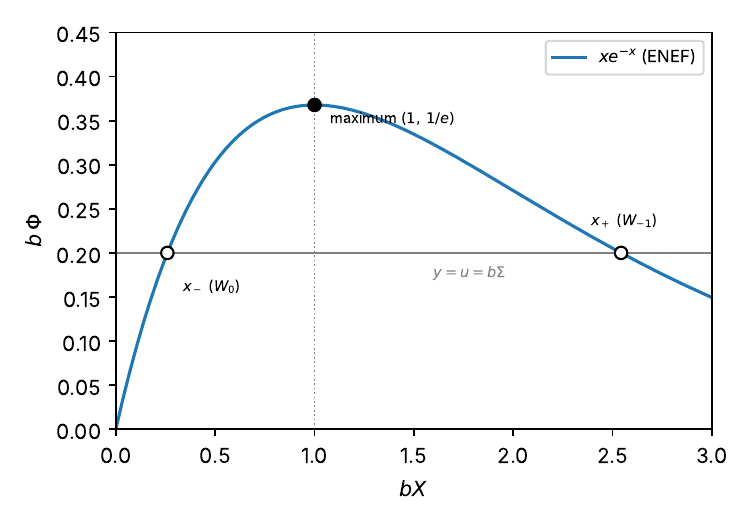}
    \caption{The constitutive map $\Phi=Xe^{-bX}$ of ENEF in the dimensionless
    variables $x=bX$ and $y=b\Phi$. The map has a maximum at $x=1$, $y=1/e$ (dot).
    A horizontal line at $y=u=b\,\Sigma(f)<1/e$ meets the curve at two points,
    $x_-<1<x_+$ (open circles), the branches $W_0$ and $W_{-1}$ of
    Eq.~\eqref{eq:LambertW-string}. For $u>1/e$ there is no intersection.}
    \label{fig:Phi}
\end{figure}

Unlike the case for the positive-exponent model, $\Phi(X)$ is not monotonic:
$\Phi'(X)=e^{-bX}(1-bX)$ vanishes at $X=1/b$, where $\Phi$ attains its
maximum $\Phi_{\max}=1/(eb)$. For $0<\Sigma<1/(eb)$ the relation has two real
positive roots, $X_-<1/b<X_+$, given by the two branches $W_0$ and $W_{-1}$, respectively; they merge at $\Sigma=1/(eb)$, and no real root exists for
$\Sigma>1/(eb)$, as shown in Fig.~\ref{fig:Phi}. The boundary condition $a'(\infty)=0$ requires $X\to0$ as
$f\to1$, where $\Sigma\to0$. This selects the admissible branch
\begin{equation}
X(f)=-{1\over b}W_0(-u),
\end{equation}
the only one continuously connected to the vacuum
$X=0$. The other branch goes like $X_+\sim b^{-1}\ln(1/\Sigma)\to\infty$ as $f\to1$. 
The
admissible branch satisfies $bX\le1$, which is precisely the hyperbolicity
condition $v_\perp^2=1-bB^2\ge0$~\cite{Boillat:1970gw,Gaete:2014nda}, since
$\Phi'(X)=e^{-bX}v_\perp^2$.

Since $\Sigma(f)$ decreases monotonically from $\Sigma(0)=q^2$ to $\Sigma(1)=0$ on
$0\le f\le1$, the argument of $W_0$ stays in its real domain for all $f$ if
and only if 
\begin{equation}
b\,q^2\le\frac1e .
\label{eq:constraint}
\end{equation}
For $bq^2<1/e$, $X(f)$ is smooth and monotonically decreasing in $f$.

Substituting the admissible branch into Eq.~\eqref{eq:constitutive-string},
and using $\sqrt{X}=|a'|/(qr)$, closes the system. In the Lambert-$W$ form, the
gauge field equation becomes
\begin{equation}
\label{a'now}
    {a'\over r}=-q\sqrt{-W_0(-u)\over b},
\end{equation}
where the negative sign follows from Eq.~\eqref{eq:constitutive-string}, since
$f^2-1\le0$. Eqs.~\eqref{eq:higgs-string} and~\eqref{a'now} constitute the
closed (first-order) Bogomol'nyi system. The corresponding potential~\eqref{eq:Vf-string} is expressed as:
\begin{equation}
\label{Vpot}
V(f)={1\over b}\left[\left(1-W_0(-u)\right)\sqrt{u\over-W_0(-u)}-1\right].
\end{equation}

\subsection{Lower bound on the energy}
\label{subsec:bound}

The first-order equations derived above identify the stressless sector
of the ENEF--Higgs theory. An important question, however, is whether
this sector also corresponds to the minimum-energy configurations
within a fixed topological sector. To address this question, we derive
an energy inequality and identify the conditions under which it is
saturated by the BPS solutions.

\begin{figure}[h]
    \centering
    \includegraphics[width=0.6\linewidth]{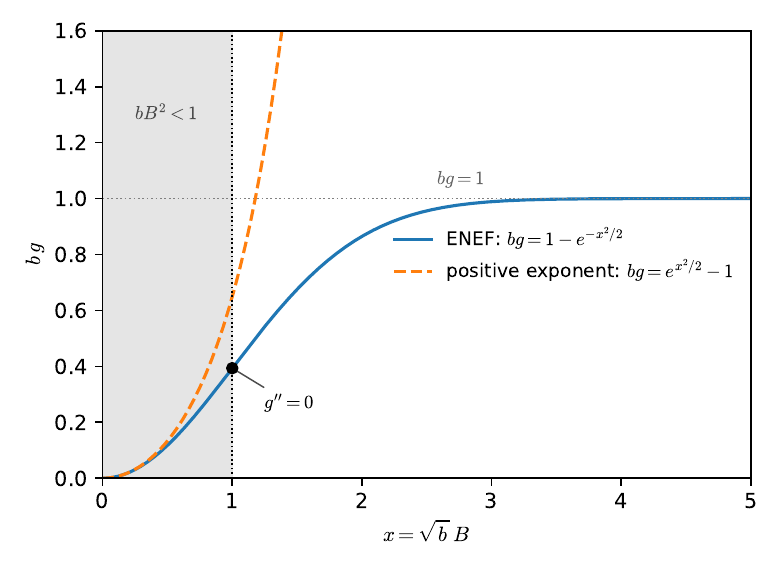}
    \caption{The magnetic energy density $g(B)$ of the two signs of the exponent in the dimensionless variables $x=\sqrt{b}\,B$ and $b\,g$. ENEF saturates at $g=1/b$ and is convex only for $bB^2<1$ (shaded; the dot marks $g''=0$), whereas for the positive exponent $g$ is convex and grows without bound.}
    \label{fig:g-of-B}
\end{figure}

The static energy per unit length is
\begin{equation}
  E=2\pi\int_0^\infty r\,dr\left[f'^2+\frac{a^2f^2}{r^2}+V(f)+g(B)\right],\qquad
  g(B)\equiv\frac{1-e^{-bB^2/2}}{b},
\end{equation}
so that 
\begin{equation}
g'(B)=Be^{-bB^2/2}, \qquad  g''(B)=e^{-bB^2/2}\left(1-bB^2\right).
\end{equation}
Hence $g$ is convex precisely in the hyperbolic domain $bB^2<1$, as shown in Fig.~\ref{fig:g-of-B}. Equivalently,
\begin{equation}
g''=e^{bX/2}\,\Phi'(X),
\end{equation}
with $\Phi=Xe^{-bX}=g'^2$.

Completing the square in the Higgs sector~\cite{Bogomolny:1975de,Casana:2015cla},
\begin{equation}
  f'^2+\frac{a^2f^2}{r^2}=\Big(f'-\frac{af}{r}\Big)^2+\frac{2aff'}{r},
\end{equation}
the cross term can be integrated by parts. Using Eq.~\eqref{boundary},
\begin{align}
  \int_0^\infty r\,dr\,\frac{2aff'}{r}
  &=\Big[a\,(f^2-1)\Big]_0^\infty+\int_0^\infty a'\,(1-f^2)\,dr\nonumber\\
  &=n+\int_0^\infty r\,dr\,\frac{a'(1-f^2)}{r}.
\end{align}
Since $a'/r=-qB$, we have 
\begin{equation}
a'(1-f^2)/r=-qB(1-f^2)\ge-q|B|\,|1-f^2|.
\end{equation}
Dropping the non-negative square, we obtain
\begin{equation}
  E\ge2\pi n+2\pi\int_0^\infty r\,h(B;f)\,dr,\qquad
  h\equiv V(f)+g(B)-q|B|\,|1-f^2|.
\end{equation}
For fixed $f$, $h$ is a function of $B$ alone. Its stationary point satisfies
$g'(B)=q|1-f^2|$, which is Eq.~\eqref{eq:constitutive-string}, and since
$\partial_B^2h=g''(B)$ is positive throughout the hyperbolic domain $bB^2<1$,
this point is the global minimum of $h$ there. 

Evaluating $h$ at the minimum,
the potential~\eqref{eq:Vf-string} can be written as
\begin{equation}
V(f)=q|1-f^2|\,B_*-g(B_*),\qquad g'(B_*)=q|1-f^2|,
\end{equation}
that is, $V$ is the Legendre transform of the gauge-field energy $g$~\cite{Plebanski:1970zz,Salazar:1987ap}. 
Consequently $h=0$ at
its minimum. On the branch $W_0$ this point satisfies $bB_*^2\le1$.
Therefore, for all configurations with $bB^2\le1$ at every point, i.e.\ in the hyperbolic
domain, $h\ge0$ and
\begin{equation}
  E\ge2\pi n,
\end{equation}
with equality for the first-order solutions. Their tension is thus
$\mu=2\pi n$, independent of $b$. Outside the hyperbolic domain the argument
fails: $g''<0$ there, and since $g<1/b$ is bounded while $qB(1-f^2)$ grows
linearly, $h\to-\infty$ as $B\to\infty$ for $f<1$, so $h$ has no minimum. In the
hyperbolic domain, $g'(B)$ increases monotonically up to its maximum
$g'(1/\sqrt b)=1/\sqrt{eb}$. The condition $g'(B_*)=q|1-f^2|$ therefore has a
solution for every $f$ if and only if $q\le1/\sqrt{eb}$, which reproduces the
existence bound~\eqref{eq:constraint}.

The bound $E\ge2\pi n$ is therefore a statement about the class of configurations with $bB^2\le1$ at every point, and within this class the first-order solutions are minimizers. For $bq^2<1/e$ the core field of the BPS string satisfies $bB_0^2<1$ strictly, so every configuration whose magnetic field is uniformly close to that of the BPS string belongs to the class, whatever the perturbation of $f$. The BPS string is thus a local minimum of the energy with respect to such perturbations. At the critical coupling $bq^2=1/e$ the core field reaches the boundary of the class, and this argument no longer applies.

The bound cannot be extended to all configurations of the ansatz. Because $g$ saturates, $g<1/b$, the flux can be concentrated in a small region at a field-energy cost that vanishes with the size of the region, and Appendix~\ref{app:collapse} exhibits finite-energy configurations with $E<2\pi n$ for $n=1$, with the energy approaching $4\pi/3$. The BPS string is therefore not a global minimum, and its tension $2\pi n$ is not a topological lower bound for the model. This is in contrast with Maxwell--Higgs theory, where the unbounded growth of $g=B^2/2$ forbids such a concentration. The configurations that lower the energy have $bB^2>1$, that is, they lie where the extraordinary mode is no longer hyperbolic. We do not examine the height of the energy barrier that separates the BPS string from them.

\section{Exact structure of the vortex core}
\label{sec:core}

From Eq.~\eqref{eq:LambertW-string}, the magnetic field is an exact function of
the Higgs profile,
\begin{equation}
B(f)=\sqrt{X(f)}=\sqrt{-\frac{W_0(-u)}{b}}.
\end{equation}

\subsection{Central field and admissible range}

At the center, $f(0)=0$, so $u(0)=bq^2$. Defining
$w_0\equiv-W_0(-bq^2)\in[0,1]$,
\begin{equation}
X(0)=\frac{w_0}{b},\qquad
B_0\equiv B(0)=\sqrt{\frac{w_0}{b}} .
\label{eq:B0}
\end{equation}
Since $\Sigma(f)\le q^2$, a real solution exists on the whole range
$0\le f\le1$ if and only if $bq^2\le1/e$. In this range $B(f)$ decreases
monotonically from $B_0$ to $0$, and the field is bounded,
\begin{equation}
q\le B_0\le\sqrt e\,q,
\end{equation}
with $B^2\le1/b$. Field-strength saturation is also the characteristic
feature of Born--Infeld electrodynamics~\cite{Bialynicki-Birula:1984daz}, whose
vortices in the Higgs model have been studied in
Refs.~\cite{Casana:2015bea,Shiraishi:1990zi,Xu:2026bdw}. 

The wave speed in the core is
\begin{equation}
v_\perp^2(0)=1-bB_0^2=1-w_0\ \ge 0,
\end{equation}
which vanishes at the critical coupling $bq^2=1/e$.
For $bq^2>1/e$ the constitutive relation has no real solution near $f=0$, so
the first-order system admits no real solution with the stated boundary
conditions. The bound $bq^2\le1/e$ coincides with the loss of hyperbolicity at the core~\cite{Schellstede:2016zue,Russo:2024kto,Russo:2024xnh}; here $v_\perp^2(B)$ is the local speed of short-wavelength perturbations, which probe the background field at a point.

This coincidence follows from Eq.~\eqref{eq:gprime-general}. Its right-hand side decreases from $q$ at the core to $0$ at infinity, so a solution on the branch connected to the vacuum $B=0$ exists on the whole range $0\le f\le1$ if and only if $q$ does not exceed the largest value of $g'$ on that branch. If $g'$ has a maximum at a finite field $B_*$, that is $g''(B_*)=0$, then
\begin{equation}
  q\le g'(B_*),\qquad B_0\le B_*,
  \label{eq:Bstar}
\end{equation}
and by Eq.~\eqref{eq:identity} the equality $B_0=B_*$ occurs exactly where $v_\perp^2(0)=0$. For ENEF, $B_*=1/\sqrt b$ and $g'(B_*)=1/\sqrt{eb}$, which is Eq.~\eqref{eq:constraint}. In terms of the constitutive map, $\Phi=g'^2$, so the maximum of $\Phi$ is the maximum of $g'$. Hence, whenever the bound on the coupling arises from a maximum of $g'$, it coincides with the loss of hyperbolicity at the core.

The coincidence is not universal. For Born--Infeld electrodynamics, $g(B)=(\sqrt{1+bB^2}-1)/b$ and $g'(B)=B/\sqrt{1+bB^2}$ is monotonic and bounded by $1/\sqrt b$, while $g''>0$ for all $B$. The BPS branch then exists for $q<1/\sqrt b$, with core field $B_0=q/\sqrt{1-bq^2}$. The coupling is bounded because $g'$ is bounded, not because $\Phi$ attains a maximum, and the core remains strictly hyperbolic, $v_\perp^2=1/(1+bB^2)>0$, in line with the good causal properties of Born--Infeld electrodynamics~\cite{Boillat:1970gw,Schellstede:2016zue,Russo:2024xnh}.

\subsection{Weak nonlinearity}
\label{subsec:weak}

For $u<1/e$, the Lambert function has the Taylor series 
\begin{equation}
-W_0(-u)=\sum_{n\ge1}n^{n-1}u^n/n!=u+u^2+\tfrac32u^3+\dots,
\end{equation}
with radius of
convergence $1/e$~\cite{Corless:1996zz,DLMF}.
It gives
\begin{align}
X(f)&=q^2(1-f^2)^2+b\,q^4(1-f^2)^4+\tfrac32\,b^2q^6(1-f^2)^6+\mathcal O(b^3),\nonumber\\
B(f)&=q(1-f^2)\left[1+\frac{bq^2}{2}(1-f^2)^2+\frac{5b^2q^4}{8}(1-f^2)^4
+\mathcal O(b^3)\right],
\label{eq:B-Maxwell-expansion}
\end{align}
where at the core, $f\to0$,
\begin{equation}
B_0=q\left[1+\frac{bq^2}{2}+\frac{5b^2q^4}{8}+\mathcal O(b^3)\right].
\label{eq:B0-Maxwell-expansion}
\end{equation}
It reduces to the Maxwell value $B_0=q$ as $b\to0$. The nonlinearity enhances the core field.

The same series gives the self-dual potential~\eqref{Vpot},
\begin{equation}
  V(f)=\frac{q^2(1-f^2)^2}{2}+\frac{b\,q^4(1-f^2)^4}{8}
  +\frac{5\,b^2q^6(1-f^2)^6}{48}+\mathcal{O}(b^3),
  \label{eq:V-series}
\end{equation}
whose first term is the Maxwell--Higgs potential. In particular
\begin{equation}
  V(0)=\frac{q^2}{2}\left[1+\frac{bq^2}{4}+\frac{5\,b^2q^4}{24}+\dots\right],
\end{equation}
so the nonlinearity raises the barrier at $f=0$ above its Maxwell value.

\subsection{Near the critical coupling}

Near the branch point, $W_0(-u)=-1+p-p^2/3+\dots$ with $p=\sqrt{2(1-eu)}$~\cite{Corless:1996zz}, so
for $bq^2\to1/e$
\begin{equation}
bB_0^2=1-p_0+\frac{p_0^2}{3}+\dots,\qquad p_0=\sqrt{2\left(1-e\,bq^2\right)},
\end{equation}
and $B_0$ approaches its saturation value $1/\sqrt b=\sqrt e\,q$ with a
square-root singularity. Near the core, for $bq^2<1/e$,
\begin{equation}
B(f)=B_0\left[1-\frac{f^2}{v_\perp^2(0)}+\mathcal O(f^4)\right],
\end{equation}
whose coefficient diverges at criticality. At $bq^2=1/e$ the expansion is
instead linear, 
\begin{equation}
B(f)=B_0\,[1-f+\mathcal O(f^2)].
\end{equation}

\section{Numerical Profiles}
\label{sec:numerics}

We numerically solve Eqs.~\eqref{eq:higgs-string} and
\eqref{a'now} for different values of the nonlinear
parameter $b$ and winding number $n$. Throughout this
section, we set $q=1$ and consider
$b=0.1,\,0.3,$ and $0.367$, together with the Maxwell limit $b=0$,, with $n=1$ and
$n=2$. All these parameter values satisfy the
admissibility condition, Eq.~\eqref{eq:constraint}.

The first-order system is integrated with an eighth-order Runge--Kutta scheme. Expanding the profile functions near the center, where
$B(f)\to B_0$, the equations give
\begin{align}
  f(r)&=C\,r^{n}\left[1-\frac{qB_0}{4}\,r^2+\mathcal O(r^4)\right],\\
  a(r)&=n-\frac{qB_0}{2}\,r^2+\mathcal O(r^{2n+2}).
\end{align}
The constant $C$ is the only free
parameter: the conditions at $r=0$ fix $a(0)=n$ but not the normalization of
$f$. It is determined by a standard bisection shooting procedure, as in Ref.~\cite{Prasetyo:2026grq}, so that
$(f,a)\to(1,0)$ as $r\to\infty$; if $C$ is too small $a$ vanishes before $f$
reaches unity, and if it is too large $f$ overshoots unity. We start the
integration at $r_0=10^{-4}$. As a check, the central field extracted
from the numerical profile agrees with Eq.~\eqref{eq:B0} to five significant
digits, and the energy per unit length reproduces $2\pi n$ to within $10^{-7}$.

\begin{figure}[h]
    \centering
    \includegraphics[width=0.6\linewidth]{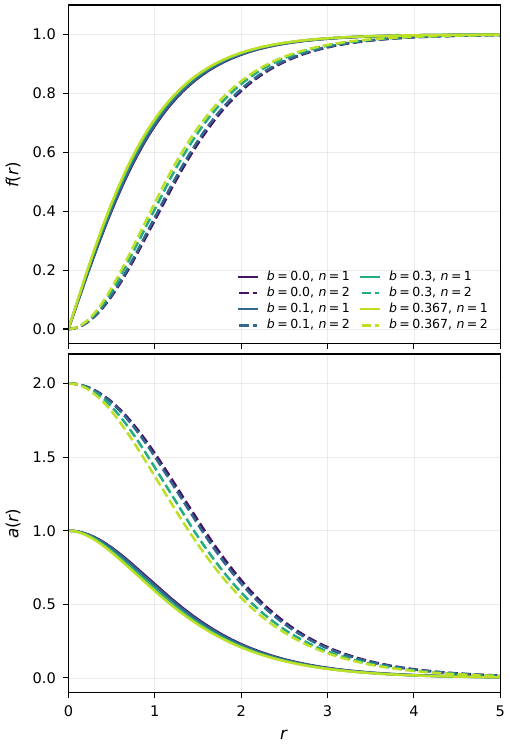}
    \caption{Numerical profiles of the scalar field $f(r)$
(top panel) and gauge field $a(r)$ (bottom panel) for
various values of $b$ with $q=1$. Solid and dashed curves
correspond to winding numbers $n=1$ and $n=2$,
respectively.}
    \label{fig:numbeta}
\end{figure}

Fig.~\ref{fig:numbeta} displays the scalar-field profile $f(r)$ and the gauge-field profile $a(r)$ for the selected values of $b$ and $n$. The profiles satisfy the prescribed boundary conditions,
interpolating between the vortex core and the
asymptotic vacuum. As $b$ increases, the vortex core becomes slightly narrower: $f(r)$ reaches
a given value at a smaller $r$ and $a(r)$ decays faster, as seen for $b=0.3$ and $0.367$. The effect is modest because the nonlinearity is confined to the core, where $bB^2$ is largest, while the tails are Maxwellian since $bX\to0$ as $f\to1$~\cite{Nielsen:1973cs,Jacobs:1978ch}. The dependence on the
winding number is also evident: configurations
with $n=2$ exhibit a broader radial structure than
those with $n=1$.

\begin{figure}[h]
    \centering
    \includegraphics[width=0.6\linewidth]{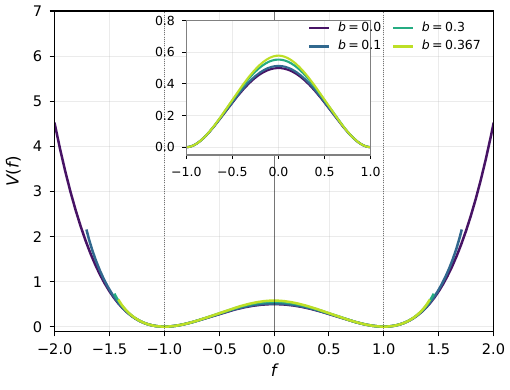}
    \caption{Scalar field potential shapes from various $b$. The plot is shown over the extended domain of $|f|$, Eq.~\eqref{eq:extend_f_domain}; each curve ends at $f_{\max}(b)$.}
    \label{fig:potential}
\end{figure}

Fig.~\ref{fig:potential} shows the corresponding $V(f)$ from Eq.~\eqref{Vpot} for the same values of $b$. The potential retains its symmetry-breaking profile. The height of this
maximum increases with $b$.
This behavior is consistent with the weak-nonlinearity
expansion discussed in Sec.~\ref{subsec:weak}.

A comment on the potential is in order. Although its original $|f|$ range is $f\in[-1,1]$, it can be extended provided that the following restriction
is taken into account. In the domain $|f|\leq1$, the reality condition is guaranteed by the constraint in Eq.~\eqref{eq:constraint}. On the other hand, in the domain $|f|>1$, the condition $u=bq^2(f^2-1)^2\leq1/e$ imposes an upper bound:
\begin{equation}
    |f|\leq f_{\text{max}}(b)
    =\sqrt{1+\frac{1}{\sqrt{ebq^2}}}.
    \label{eq:extend_f_domain}
\end{equation}
Beyond this range of $|f|$, $W_0(-u)$ becomes
complex. Fig.~\ref{fig:potential} therefore
displays the potential over its extended real domain.
We emphasize that this extension is mathematical
in nature, whereas the physical vortex profiles
remain within the interval $0\leq f\leq1$. Since the potential is real only for $|f|\le f_{\max}(b)$, the self-dual theory is defined only on this bounded domain of the scalar field; this does not affect the strings, whose profiles remain in $0\le f\le1$.

\begin{figure}[h]
    \centering
    \includegraphics[width=0.6\linewidth]{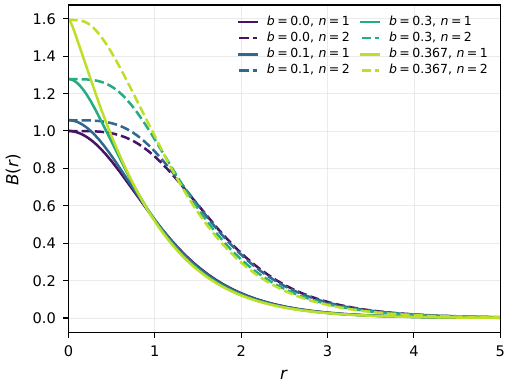}
    \caption{Magnetic field profile $B(r)$ for the same values of $b$ and $n$ as in Fig.~\ref{fig:numbeta} (solid: $n=1$, dashed: $n=2$).}
    \label{fig:B_of_r}
\end{figure}

Fig.~\ref{fig:B_of_r} shows the corresponding
magnetic-field profiles reconstructed from the numerical scalar-field solutions using
Eq.~\eqref{eq:LambertW-string}. The magnetic field is maximal at the vortex center and decreases monotonically toward zero as $r\to\infty$. Its central value is given analytically by Eq.~\eqref{eq:B0} and increases with the nonlinear parameter $b$. This enhancement is consistent with the weak-nonlinearity expansion in
Eq.~\eqref{eq:B0-Maxwell-expansion}.

For a fixed value of $b$, the central magnetic field
is independent of the winding number, since
$f(0)=0$ for all $n$. Nevertheless, the radial
distribution of the magnetic field becomes broader
as the winding number increases. This behavior
reflects the more extended scalar and gauge-field
profiles of higher-winding configurations. These
results demonstrate how the nonlinear parameter
$b$ and the winding number $n$ independently
influence the magnetic structure of the BPS vortices.
In the Maxwell limit $b\to0$, the magnetic-field
relation reduces to
$B(r)=q\left(1-f(r)^2\right)$, recovering the standard
Abelian-Higgs result.

\section{Comparison with the positive-exponent model}
\label{sec:positive}

\begin{figure}[h]
    \centering
    \includegraphics[width=0.6\linewidth]{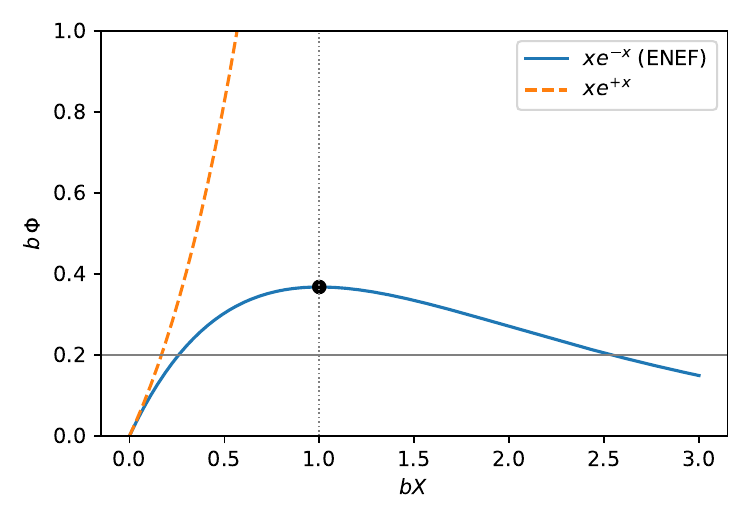}
    \caption{The constitutive maps of the two signs of the exponent in the
    dimensionless variables $x=bX$ and $y=b\Phi$: ENEF, $y=xe^{-x}$, with a
    maximum at $x=1$, and the positive exponent, $y=xe^{x}$, which is
    monotonic and onto $[0,\infty)$.}
    \label{fig:Phi-both}
\end{figure}

The relations of Sec.~\ref{subsec:convexity} and Eq.~\eqref{eq:gprime-general} allow us to treat the model of Eq.~\eqref{expkruglov}, which has the opposite sign of the exponent. For this Lagrangian one has $\mathcal L_{\mathcal F}=-e^{b\mathcal F}$ and
\begin{equation}
  g(B)=\frac{e^{bB^2/2}-1}{b},\qquad
  g'(B)=Be^{bB^2/2},\qquad
  g''(B)=e^{bB^2/2}\left(1+bB^2\right)>0 .
\end{equation}
Eq.~\eqref{eq:gprime-general} gives the constitutive relation
\begin{equation}
  \Phi_+(X)\equiv Xe^{bX}=\Sigma(f),
\end{equation}
where now $\Phi_+'(X)=e^{bX}(1+bX)>0$. The map is monotonic and onto $[0,\infty)$, so it has no maximum (see Fig.~\ref{fig:Phi-both}) and a single real root exists for every $f$ and every $b>0$,
\begin{equation}
  X(f)=\frac{1}{b}\,W_0(u),\qquad u=b\,q^2(1-f^2)^2 .
\end{equation}

Only the principal branch appears, and there is no analog of the bound $bq^2\le1/e$. The first-order system consists of $f'=\pm af/r$ and
\begin{equation}
  \frac{a'}{r}=-q\sqrt{\frac{W_0(u)}{b}},\qquad
  V(f)=\frac1b\left[1-\left(1-W_0(u)\right)\sqrt{\frac{u}{W_0(u)}}\,\right],
\end{equation}
with the weak-field expansions
\begin{align}
  V(f)&=\frac{q^2(1-f^2)^2}{2}-\frac{b\,q^4(1-f^2)^4}{8}
  +\frac{5\,b^2q^6(1-f^2)^6}{48}+\mathcal O(b^3),\nonumber\\
  B_0&=q\left[1-\frac{bq^2}{2}+\frac{5b^2q^4}{8}+\mathcal O(b^3)\right],
\end{align}
which can be obtained from Eqs.~\eqref{eq:V-series} and \eqref{eq:B0-Maxwell-expansion} simply by transforming $b\to-b$. Thus the nonlinearity now lowers the core field, $B_0<q$, since $W_0(u)<u$, and the barrier at $f=0$ is lowered. For large $bq^2$ the core field grows only logarithmically, $B_0^2\simeq\ln(bq^2)/b$.

Since $g''>0$ for all $B$, the function $h(B;f)$ of Sec.~\ref{subsec:bound} is convex without restriction, and the Legendre transform $V=q(1-f^2)B_*-g(B_*)$ exists for every $f$. Within the cylindrically symmetric ansatz, the inequality $E\ge2\pi n$ then holds for all configurations, with tension $\mu=2\pi n$ again independent of $b$. The propagation properties, however, are the opposite of those of ENEF,
\begin{equation}
  v_\perp^2=1+bB^2>1,\qquad v_\perp^2(0)=1+W_0(bq^2),
\end{equation}
so that the extraordinary mode is superluminal wherever $B\neq0$. The two signs therefore complement each other, Table~\ref{tab:signs}. The positive-exponent model has BPS strings for any coupling and a global energy bound, but its core is superluminal. The ENEF model restricts the coupling to $bq^2\le1/e$, and in exchange its core stays hyperbolic and subluminal, but the energy bound holds only in the hyperbolic domain, and the BPS strings are not global minima of the energy (Sec.~\ref{subsec:bound} and Appendix~\ref{app:collapse}). The two exponentials thus exchange a global energy bound for subluminal propagation in the core. This exchange is specific to the exponential endpoint of the Kruglov family: in the magnetic sector, for $1/2\le\sigma<1$ the model is subluminal and the bound is global~\cite{Prasetyo:2026grq,Russo:2024kto,Russo:2024xnh}.

\begin{table}[h]
\caption{Comparison of the two signs of the exponent for static magnetic BPS
strings. Here $u=bq^2(1-f^2)^2$, and $W_0$ is the principal branch of the
Lambert function.}
\label{tab:signs}
\begin{ruledtabular}
\begin{tabular}{lcc}
 & ENEF, $e^{-b\mathcal F}$ & positive exponent, $e^{b\mathcal F}$\\
\hline
Energy density $g(B)$ & $(1-e^{-bB^2/2})/b$ & $(e^{bB^2/2}-1)/b$\\
Constitutive map $\Phi(X)$ & $Xe^{-bX}$, maximum at $X=1/b$ & $Xe^{bX}$, monotonic\\
Admissible root $X$ & $-W_0(-u)/b$ & $W_0(u)/b$\\
Existence & $bq^2\le1/e$ & all $b>0$\\
Core field & $q\le B_0\le\sqrt e\,q$ & $B_0<q$\\
Squared phase velocity $v_\perp^2(B)$ & $1-bB^2\in[0,1]$ & $1+bB^2>1$\\
Velocity in the core $v_\perp^2(0)$ & $1+W_0(-bq^2)$ & $1+W_0(bq^2)$\\
Domain of $E\ge2\pi n$ & $bB^2\le1$ & all $B$\\
\end{tabular}
\end{ruledtabular}
\end{table}

\section{Conclusions}
\label{sec:conclusions}

First-order formalisms have been developed for a wide class of generalized gauge theories~\cite{Bazeia:2005tj,Casana:2015cla,Adam:2016ipc}, but their application to nonlinear electrodynamics is considerably more involved. The nonlinear gauge sector makes the magnetic field the solution of an implicit constitutive relation, so the standard Bogomol'nyi completion of the static energy does not yield explicit first-order equations. In this work we carried out a first-order construction for the Abelian Higgs model coupled to exponential electrodynamics and determined the domain in which the resulting energy bound holds. We studied the ENEF model, a variant of the exponential endpoint of the Kruglov family~\cite{Kruglov:2016uzf,Hendi:2012zz,Hendi:2013dwa} in which the extraordinary mode in a magnetic background is subluminal for $bB^2<1$.

Following the stressless method of our study of Kruglov strings~\cite{Prasetyo:2026grq}, the gauge sector reduces to the algebraic constitutive relation, Eq.~\eqref{PhiG}. Its admissible root is given in closed form by the principal branch of the Lambert-$W$ function~\cite{Corless:1996zz}, which yields explicit expressions for the magnetic field, the gauge equation and the potential in terms of the Higgs profile. The tension of the BPS string is $\mu=2\pi n$, independent of $b$. The stressless condition is a local requirement stronger than Derrick's virial identity~\cite{Derrick:1964ww}, which holds for every finite-energy solution, and it selects the BPS sector; it does not by itself show that the first-order solutions minimize the energy.

The existence of the BPS branch is decided by the constitutive map before any differential equation is solved. The map $\Phi$ has a maximum at $bX=1$, so the first-order system has a real solution on the whole range $0\le f\le1$ if and only if $bq^2\le1/e$. Only the branch $W_0$ is connected to the vacuum, and it satisfies $bX\le1$. The core field is then bounded, $q\le B_0\le\sqrt e\,q$, so the nonlinearity can enhance it by at most a factor $\sqrt e\simeq1.65$, and all quantities reduce to those of the Maxwell--Higgs vortex as $b\to0$.

The magnetic energy density $g(B)=-\mathcal L(B^2/2)$ controls both existence and propagation through Eq~\eqref{eq:identity}. At the critical coupling the existence bound coincides with the loss of hyperbolicity of the extraordinary mode at the core~\cite{Boillat:1970gw,Schellstede:2016zue,Russo:2024kto,Russo:2024xnh}, $v_\perp^2(0)=0$. This follows from the identity whenever the bound on the coupling arises from a maximum of $g'(B)$, and is not a special property of the exponential model. It is not universal: for Born--Infeld electrodynamics~\cite{Born:1934gh,Bialynicki-Birula:1984daz} the coupling is bounded because $g'$ is bounded, while the core remains strictly hyperbolic.

The energy bound has a limited domain. Completing the square gives $E\ge2\pi n$ for all configurations with $bB^2\le1$ at every point, where $g$ is convex and the potential is its Legendre transform~\cite{Plebanski:1970zz,Salazar:1987ap}. For $bq^2<1/e$ the BPS string has $bB_0^2<1$ strictly, so it is a local minimum of the energy against perturbations that keep $bB^2<1$. It is not a global minimum. Since $g<1/b$, the flux can be squeezed into a small area at a field-energy cost that vanishes with the area, and the trial configuration of Appendix~\ref{app:collapse} has an energy that approaches $4\pi/3<2\pi$. The tension $2\pi n$ is therefore not a topological lower bound, in contrast with the Maxwell--Higgs theory, where $g=B^2/2$ makes the field energy of such a configuration diverge.

The comparison with the positive-exponent model, Table~\ref{tab:signs}, shows what the choice of sign costs. For the positive exponent $g$ is convex for every $B$, BPS strings exist for every coupling and $E\ge2\pi n$ holds for all configurations of the ansatz, but the extraordinary mode is superluminal wherever $B\neq0$~\cite{Schellstede:2016zue,Russo:2024xnh}. The ENEF model is subluminal and hyperbolic only for $bB^2<1$; in exchange, the coupling is restricted to $bq^2\le1/e$ and the energy bound holds only on that domain. This exchange is specific to the exponential endpoint of the Kruglov family: for $1/2\le\sigma<1$ the extraordinary mode is already causal in the magnetic sector and $g$ is convex for all $B$~\cite{Prasetyo:2026grq,Russo:2024kto,Russo:2024xnh}. The existence of a BPS bound therefore does not by itself guarantee causal propagation in the core, and subluminality alone does not ensure that the BPS string minimizes the energy; the relevant property is the convexity of $g$.

We solved the first-order system numerically for several values of $b$ and for $n=1,2$. The profiles interpolate between the core and the vacuum, the central field extracted from the numerical solution agrees with the analytic value, and the energy per unit length reproduces $2\pi n$. The nonlinearity modifies only the core, where $bB^2$ is largest, while the tails remain Maxwellian~\cite{Nielsen:1973cs,Jacobs:1978ch}.

We should also comment on the scope of the causal statements. The speed $v_\perp^2$ was derived for perturbations of a constant magnetic background and is used here as the local speed of short-wavelength perturbations in the string. The strings probe only a purely magnetic background, whereas the full causality and hyperbolicity conditions of Refs.~\cite{Schellstede:2016zue,Russo:2024kto,Russo:2024xnh} are formulated for generic electromagnetic backgrounds. The existence of regular BPS strings in the ENEF--Higgs theory should therefore not be regarded as a proof of the causal consistency of the complete theory, and the effect of the Higgs sector on the propagation of electromagnetic perturbations is beyond the scope of the present work.

Several questions remain open. We have not determined the height of the energy barrier that separates the BPS string from configurations with $bB^2>1$, nor whether non-BPS string solutions exist for $bq^2>1/e$, where the first-order branch does not. The criterion based on the constitutive map can be applied to other nonlinear gauge sectors, including the Kruglov family at finite $\sigma$ and its non-Abelian generalizations~\cite{Atmaja:2014fha,Atmaja:2015umo,Acalapati:2023rxf}, where it would be interesting to see whether analogous restrictions on the parameter space arise. For the exponential theory itself, it remains to be determined whether multi-string solutions with arbitrary centers exist, as proven for the Maxwell--Higgs model~\cite{Taubes:1979tm,Weinberg:1979er,Jaffe:1980mj}, and whether the stressless construction extends to curved space, where the tension would fix the deficit angle~\cite{Comtet:1987wi,Vilenkin:2000jqa}. Finally, the strings studied here have no electric field, and a dyonic extension would require the full characteristic analysis of the theory.

\appendix

\section{A finite-energy configuration below the BPS tension}
\label{app:collapse}

We show that the bound $E\ge2\pi n$ of Sec.~\ref{subsec:bound} does not hold for all configurations of the cylindrically symmetric ansatz, so that the BPS string is not a global minimum of the energy. Take $n=1$ and the trial profiles
\begin{equation}
  f(r)=\frac rR,\quad a(r)=1-\frac{r^2}{R^2}\qquad(r<R),\qquad
  f=1,\quad a=0\qquad(r\ge R).
\end{equation}
They satisfy the boundary conditions~\eqref{boundary}, so they carry the same flux, $2\pi/q$, as the BPS string. The magnetic field is uniform inside the core, $B=2/(qR^2)$, and vanishes outside. It is discontinuous at $r=R$, so the configuration is only an admissible finite-energy trial and not a solution; smoothing the discontinuity changes the energy by an arbitrarily small amount.

The three contributions to the energy are as follows. With $s=r/R$, the Higgs sector gives
\begin{equation}
  2\pi\int_0^R r\,dr\left[f'^2+\frac{a^2f^2}{r^2}\right]
  =2\pi\int_0^1 s\,ds\left[1+(1-s^2)^2\right]=\frac{4\pi}3,
\end{equation}
independently of $R$. Since $g(B)<1/b$ and $V(f)\le V(0)$ for $0\le f\le1$, the field and potential sectors obey
\begin{equation}
  2\pi\int_0^R r\,dr\left[V(f)+g(B)\right]\le\pi R^2\left(V(0)+\frac1b\right).
\end{equation}
Therefore
\begin{equation}
  E\le\frac{4\pi}3+\pi R^2\left(V(0)+\frac1b\right)<2\pi
  \qquad\text{for}\quad R^2<\frac{2}{3\left(V(0)+1/b\right)},
\end{equation}
and $E\to4\pi/3$ as $R\to0$. Table~\ref{tab:collapse} gives the numerical values of the exact energy of this configuration.

\begin{table}[h]
\caption{Energy $E$ of the trial configuration for $q=1$, $n=1$ and two values of $b$. The BPS tension is $2\pi\simeq6.283$ and the limit $R\to0$ is $4\pi/3\simeq4.189$.}
\label{tab:collapse}
\begin{ruledtabular}
\begin{tabular}{lccccc}
$R$ & 1 & 0.3 & 0.1 & 0.03 & 0.01\\
\hline
$E$ ($b=0.1$) & 10.416 & 7.064 & 4.508 & 4.218 & 4.192\\
$E$ ($b=0.3$) & 9.467 & 5.181 & 4.299 & 4.199 & 4.190\\
\end{tabular}
\end{ruledtabular}
\end{table}

The origin of this behavior is the saturation of $g$. Squeezing the flux into an area of order $R^2$ costs a field energy bounded by $\pi R^2/b$, which vanishes with $R$. In Maxwell--Higgs theory, $g=B^2/2$, the same configuration has field energy $2\pi/(q^2R^2)$, which diverges as $R\to0$, and this is what enforces the bound. The BPS solution has $E=2\pi n$ and therefore is not the global minimum within the ansatz. Its local stability within the class $bB^2\le1$ is addressed in Sec.~\ref{subsec:bound}.

\section*{Acknowledgement}

We thank Ury Ubaydillah for fruitful discussions. This research is funded by the Indonesian Endowment Fund for Education (LPDP) on behalf of the Indonesian Ministry of Higher Education, Science and Technology and managed under the Global Reach UI Program (Contract No.~0791/DIRBAGA/V/2026 and 146/PKS/R/UI/2026). 
IP is funded by the Internal Research Grant Program of CRCS Sampoerna University No. 027/IRG/SU/AY.2026-2027.

\section*{Declaration of generative AI and AI-assisted technologies in the manuscript preparation process}

During the preparation of this work the authors used Claude (Anthropic), Deepseek, and Qwen for mathematical cross-checking of our analytical derivations, numerical
verification, and language editing. After using this tool, the authors reviewed and edited the content as needed and take full responsibility for the content of the
publication. The authors conceived the research idea, formulated the model and
research strategy, and verified all analytical and numerical results.

\end{document}